\documentclass[trackchanges]{aastex701}
\newcommand{\rd}{\color{black}}

\begin{document}

\title{{\rd PDS70: A Scaled Version of the Early Solar System}}

\author[0000-0001-6730-7857]{Rogerio Deienno}
\affiliation{Solar System Science \& Exploration Division, Southwest Research Institute, 1301 Walnut Street, Suite 400, Boulder, CO 80302, USA}
\email[show]{rogerio.deienno@swri.org}
\correspondingauthor{Rogerio Deienno}

\author[0000-0001-8476-7687]{Alessandro Morbidelli}
\affiliation{Coll\`ege de France, CNRS, PSL Univ., Sorbonne Univ., Paris, 75014, France}
\affiliation{D\'epartement Lagrange, University of Nice–Sophia Antipolis, CNRS, Observatoire de la C\^ote d'Azur, Nice, France.}
\email{Alessandro.Morbidelli@oca.eu}

\author[0000-0002-4547-4301]{David Nesvorn\'y}
\affiliation{Solar System Science \& Exploration Division, Southwest Research Institute, 1301 Walnut Street, Suite 400, Boulder, CO 80302, USA}
\email{david.nesvorny@swri.org}

\begin{abstract}

High-resolution ALMA observations reveal that ringed structures are common in protoplanetary disks, suggesting that planet formation proceeds in spatially discrete reservoirs. Cosmochemical and dynamical constraints indicate that the solar system followed this pattern, with
two chemically distinct non-carbonaceous (NC) {\rd rings} in the terrestrial planet region$-$both interior to $\approx$~2~au$-$and at least one exterior carbonaceous (CC) reservoir from which the giant planets formed.
Building on recent models that reproduce the terrestrial planets' masses and orbits via convergent migration in a MHD wind-depleted disk, we follow this two-source NC-ring framework to quantify dust production during terrestrial planet accretion. We perform N-body simulations of accretion during the protoplanetary disk phase while modeling collisional fragmentation and assuming that the NC {\rd rings} were isolated from an influx of outer-CC solids.
We find that collisions between growing embryos and planetesimals generate a sustained steady-state population of dust at median rates of 0.03$-$0.14~M$_{\oplus}$~My$^{-1}$ (up to 0.13$-$0.34~M$_{\oplus}$~My$^{-1}$). {\rd Estimates of dust dynamical lifetime
further indicate that the steady-state of dust mass expected to survive in the system over million year timescale could reach 0.01$-$0.03~M$_{\oplus}$,} closely matching estimates of the {\rd lower boundary of} dust mass in the inner disk of the protoplanetary system PDS~70 (0.04$-$0.31~M$_{\oplus}$). 
This provides evidence that the young solar system, in its protoplanetary disk phase, would broadly appear to ALMA as a collisionally generated dusty inner disk inside a broad disk cavity opened by two giant planets, thus making PDS~70 a {\rd scaled version} of our early solar system.

\end{abstract}



\section{Introduction} \label{sec:intro}

High-resolution surveys with the Atacama Large Millimeter/submillimeter Array (ALMA) have revealed that ring and gap structures are ubiquitous features in protoplanetary disks \citep[e.g.,][]{Andrews2018}. These substructures are commonly interpreted as signatures of dust trapping in pressure maxima and they suggest that planet formation proceeds in spatially discrete reservoirs rather than in a smooth, radially uniform disk \cite[e.g.,][]{Pinte2023}. 

Independent lines of evidence from meteoritics and cosmochemistry support a multi-ring origin for the solar system. In particular, the well-known isotopic dichotomy between non-carbonaceous (NC) and carbonaceous (CC) iron meteorites indicates that the early solar protoplanetary disk was partitioned into at least two distinct planetesimal-forming reservoirs that remained partially isolated for several million years \citep[e.g.,][]{Kruijer2017}. In this framework, {\rd a $\approx$~0.3~au wide} inner NC-dominated ring would have given rise to terrestrial planets {\rd \citep{Hansen2009}}, while an outer CC-rich ring supplied the building blocks of the giant planet cores \citep[e.g.,][]{Morbidelli2022}. This picture naturally links the ALMA-observed ring structures to the chemical and isotopic architecture of our own planetary system \citep[e.g.,][]{Lichtenberg2021,Izidoro2022}.

Recent geochemical constraints further refine this scenario by pointing to an additional radial structuring within the inner solar system NC-reservoir itself. {\rd First there is the fact that Earth is found to be an end member in almost every isotope measured system and thus is unlikely to be assembled from known meteorite populations \citep{Burkhardt2021}. This motivated the proposal that Earth formed primarily from unsampled inner-ring material. Second, there is t}he fact that Mars is more oxidized and Mercury more reduced than Earth \citep{McCoy2022,Grewal2024}. {\rd Together, it is difficult to reconcile both isotopic and oxidation states of all terrestrial planets if they} accreted from a single chemically homogeneous {\rd and $\approx$~0.3~au wide narrow} inner {\rd ring} \citep{Dale2025}. 
{\rd This is because significant compositional gradients are not expected to exist in such a narrow ring, but even if it existed, rapid mixing, especially during embryo formation, would lead all planets and embryos to have similar bulk compositions in the end.} 

This interpretation of the compositional gradients inferred from {\rd isotopes and} planetary oxidation states suggests the existence of two chemically distinct NC-rings (an inner reduced and an outer oxidized) in the region where the terrestrial planets accreted.
In this scenario, Mercury, Venus, and Earth originate mostly from the inner reduced {\rd and likely unsampled} reservoir interior to $\approx$~0.7 au, while Mars is primarily formed from material in an outer more oxidized ring exterior to $\approx$~1.5 au{\rd , similar to ordinary chondrites found in the asteroid belt} \citep{Nesvorny2025,Goldberg2026}. 

Considering that the solar system protoplanetary disk evolution was such that it followed depletion by magnetically driven winds \citep[e.g.,][]{Suzuki2016}, disk–planet interactions would drive convergent migration of growing proto-planets \citep[e.g.,][]{Ogihara2024}.
Such convergent migration is the key to reproducing the observed orbital spacing and masses of terrestrial planets \citep[e.g.,][]{Broz2021,Woo2023}, especially the separation between Venus and Earth \citep[e.g.,][]{Nesvorny2021,Clement2023}. 

In the present work, we adopt this state-of-the-art view of terrestrial planet formation from two source reservoirs \citep{Nesvorny2025} as a framework to quantify the dust production associated with the growth of the terrestrial planets. We perform N-body simulations that track planetary accretion from two inner-disk rings while accounting for collisional fragmentation. Our goal is to determine the production rate of dust during the epochs when protoplanet precursors of Earth, Venus, Mercury, and Mars are growing from their respective reduced and oxidized reservoirs after Jupiter has completely closed the dust supply from the outer solar system \citep[e.g.,][]{Kruijer2020,Morbidelli2022}. Our modeling provides a first one-to-one quantitative comparison of the solar system early stages to the observed protoplanetary disk PDS~70.

PDS~70 is {\rd estimated to be a 0.76$\pm$0.02~M$_{\odot}$ and} 5.4{\rd $\pm$1.0}~Myr-old K7~T~Tauri star {\rd \citep{Muller2018,Haffert2019}} in the Sco-Cen star-forming region at a distance of 112.39~$\pm$~0.24~pc \citep{Gregorio-Hetem1992,Riaud2006}{\rd . It} hosts one of the most extensively studied protoplanetary disks, composed of an inner dusty-disk, a broad cavity and a bright outer disk \citep{Hashimoto2012,Dong2012}. The inner disk \cite[presumably depleted of primordial dust;][]{Perotti2023} 
possesses a substructured dust signature \citep{Isella2018,Balsalobre-Ruza2023,Balsalobre-Ruza2026}, 
outer edge at 11$-$16~au \citep{Casassus2022} and an estimated total dust mass budget of 0.04$-$0.31~M$_{\oplus}$ \citep{Fasano2025}. The cavity is $\approx$~50~au in radius \citep{Keppler2018} and is strongly depleted, containing only $\approx$~1\% of the dust density of the outer disk \citep{Wahhaj2024}. The outer disk extends to $\approx$ 100~au and shows a peak of the gas surface density near 75~au \citep{Portilla-Revelo2023}.
Within the cavity lie two confirmed giant planets, PDS~70~b at $\approx$~20~au and PDS~70~c at $\approx$~34~au
\citep{Keppler2018,Wagner2018,Christiaens2019,Haffert2019,Mesa2019} likely blocking the dust influx from the outer to the inner disk. 
A variable circumplanetary disk is also detected around PDS~70~c \citep{Isella2019,Benisty2021,Casassus2022}.

We restricted our simulations to the gas-rich epoch of protoplanetary disk evolution, i.e., approximately the first 5~My after calcium–aluminum-rich inclusion (CAI) formation, which is consistent with paleo-magnetism constraints on the lifetime of the solar nebula \citep{Weiss2021} and the age of PDS~70. Our results indicate that dust production in the terrestrial region reaches a sustained steady-state. We argue that$-$ignoring fine sub-structures in the dust orbital distribution$-$our early solar system during its protoplanetary disk phase would broadly be seen by ALMA as a scaled {\rd version} of PDS~70 with (i) two gas giants within a disk cavity in distant orbits that prevent the cross of dust from the outer to the inner disk (thus preserving the isotopic dichotomy) and (ii) dust being produced as debris in the inner disk during the growth of terrestrial planets.

This paper is organized as follows. In section \ref{sec:method} we describe our methods and simulations in more detail. Section \ref{sec:results} is dedicated to presenting and discuss our main results. We provide final remarks and conclusions in section \ref{sec:conclusion}.

\section{Methods} \label{sec:method}

We conducted terrestrial planet formation simulations starting from planetesimal-sized objects that were tracked over 5~My within the solar nebula. We studied cases from two source reservoirs as in \citet{Nesvorny2025}, following their best case {\tt model203}, i.e., same gas surface density parameters and semi-major axis distribution for planetesimals in both inner and outer {\rd rings. As in \cite{Nesvorny2025} we also included Jupiter and Saturn in the simulations following expectations from their 3:2 mean motion resonant pre-giant planet instability orbits \citep{Nesvorny2012,Deienno2017}, i.e., having nearly circular and planar orbits with $a_{\rm j}\approx$~5.47~au}. We varied the total mass of the disk, the initial size of the planetesimals, and the time scale for the gas disk decay. 

{\rd We assumed the gas disk exponentially dispersed over timescales $\tau_{\rm gas}$ of 1, 2, and 3~My. We consider gas depletion was uniform across the disk. This is because our simulations do not take into account MHD disk evolution self-consistently. Following \cite{Nesvorny2025}, for consistency, we assume that after the disk developed a positive inner pressure gradient \citep{Ogihara2024} it would simply decay over time. We acknowledge that this is a simplification, but leave the implementation of self-consistent evolution for future work.} 

{\rd Nebular gas prescriptions and migration torque forces were also included following the same methods described in \cite{Nesvorny2025} to account for convergent migration on growing proto-planets and aerodynamic drag on planetesimals. Unlike \cite{Nesvorny2025} which considered planetesimals with fixed D~=~100~km, our planetesimal population follows an evolving size-frequency distribution (SFD; see below) derived from collisional cascade and each individual planetesimal in the simulation feels the aerodynamic drag according to their current sizes in the simulation \citep[see also][]{Walsh2019,Deienno2025}. }

Simulations were performed with the N-body code {\tt LIPAD} \citep{Levison2012}, a Lagrangian code that uses the collisional scaling from \citet{Benz1999}. {\tt LIPAD} is a well tested and benchmarked code ideal for studying the growth of sub-kilometer-sized planetesimals through their accretion and collisional fragmentation histories until they become planets \citep[e.g.,][]{Deienno2019,Walsh2019} as we do in the present work. {\tt LIPAD} can self-consistently follow the evolution of the SFD of planetesimals during their collisional evolution and fully gravitationally interacting dynamics \citep[see][for a relevant review of the evolution of the SFD of terrestrial leftover planetesimals]{Deienno2025}.  

To keep simulations trackable, {\tt LIPAD} uses Lagrangian particles, called tracers, to represent a large number of planetesimals with similar size and orbits. Given its complexity, we highly encourage the reader to look at \cite{Levison2012} for a more detailed description of tracers and their dynamics and interactions, both among themselves and with embryos, i.e., fully interacting N-body particles. For what is relevant for our work, and as described by \cite{Levison2012}, {\tt LIPAD} uses statistical algorithms that follow the velocity and size evolution of the tracers due to close gravitational encounters and physical collisions with one another to accurately model the wholesale redistribution of planetesimals they represent.

In our simulations, tracers have initial mass M$_{\rm tr}=$~0.005~M$_{\oplus}$ each and fixed density $\rho=$~3~g/cm$^3$. The number of planetesimals, n$_{\rm p}$, of a certain size, r$_{\rm p}$, represented by a tracer is determined as n$_{\rm p}=$ 3M$_{\rm tr}$/(4$\pi\rho$r$_{\rm tr}^3$), where r$_{\rm tr}=$~r$_{\rm p}$ is the radius of the tracer carrying these n$_{\rm p}$ planetesimals. Note that, as n$_{\rm p}\propto {\rm r_{\rm tr}^{-3}}$, the smaller the tracer size, the larger the number of planetesimals it represents. Once n$_{\rm p}$ reaches unity for a certain tracer in the size evolution, that tracer is then promoted to an embryo and exits statistical algorithms, thus becoming a fully interacting N-body particle.  
The mass of individual planetesimals, m$_{\rm p}$, 
is defined as m$_{\rm p}=$ M$_{\rm tr}$/n$_{\rm p}$. 

We discarded objects that collisionally evolved to sizes below D~=~1~m, assuming those would rapidly grind down to dust and no longer contribute to the accretion process \citep{Deienno2020,Deienno2022,Deienno2024}. In other words, for the purpose of this work we consider dust every planetesimal that collisionally evolved to D~$<$~1~m and compute their total cumulative mass. Every other planetesimal or collisional fragment with D~$>$~1~m is an active object in the simulation. 

{\tt LIPAD} is also proven to be capable of resolving the dynamics of pebbles and pebble accretion onto growing embryos \citep[e.g.,][]{Levison2015b,Kretke2014} while accounting for inefficiencies related to growing objects that are scattered off-plane to inclined orbits \citep{Levison2015a}. Depending on the radial distances and local gas density some dust grains produced in collisions could mutually coagulate, producing larger pebble-size objects that would again participate in the planet growth process if their Stokes number is large enough \citep[e.g.,][]{Lambrechts2014}. Ideally we should consider this effect, however, given the level of complexity and uncertainties involved in this process, we leave the attempt of such implementation for future work. Here, we are only interested in computing the amount of dust that is likely to be produced during the accretion of our terrestrial planets based on state-of-the-art modeling and compare results to observed features found on PDS~70 system. To that goal, our method is sufficient. 

\begin{figure}[h!]
\centering
\includegraphics[width=0.35\linewidth]{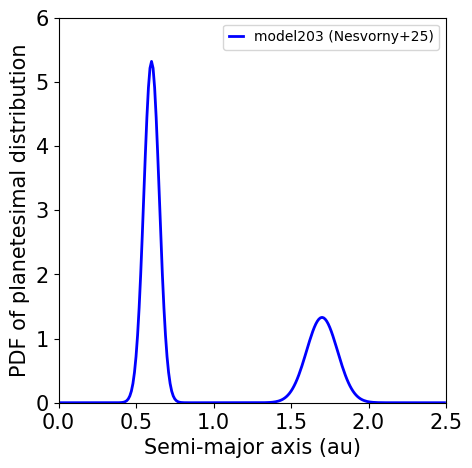}
\caption{The initial radial distribution of terrestrial planetesimals in the successful two-source {\tt model203} from \cite{Nesvorny2025}. All of our simulations adopt this same initial planetesimal radial distribution.
\label{fig:fig1}}
\end{figure}

We considered several different initial total masses for each inner (reduced) and outer (oxidized) NC-rings (hereafter simply referred as inner and outer rings). Those were: M$_{\rm inner}=$~[1.40$-$2.40]~M$_{\oplus}$ and M$_{\rm outer}=$~[0.70$-$1.70]~M$_{\oplus}$, both with increments of $\Delta$M~=~0.25~M$_{\oplus}$ between cases (i.e., 5 different mass per disk). \cite{Nesvorny2025} best case {\tt model203} considered M$_{\rm inner}=$~1.40~M$_{\oplus}$ and M$_{\rm outer}=$~0.70~M$_{\oplus}$. The number of initial tracers in the simulations varied accordingly to accommodate the total disk masses in each case. We kept the initial semi-major axis distribution of planetesimals in the inner and outer NC-rings the same as in \cite{Nesvorny2025} best case {\tt model203} 
(Figure~\ref{fig:fig1}).

We gave our initial planetesimal population a cumulative SFD following ${\rm N(>D) \propto D^{-q}}$ adopting: (i) $q=$~0 and all planetesimals with D~=~100~km \citep{Klahr2021}, and (ii) $q=$~4.5 for 100~km~$<$~D~$<$~1000~km with $q=$~1.5 for D~$<$~100 km \cite[e.g.,][]{Youdin2005}. These are the two most accepted predictions for the initial size distribution of planetesimals coming from streaming instability simulations. In the beginning of the simulations both inner and outer NC-ring planetesimals had the same SFD cumulative slope, i or ii, for a given (M$_{\rm inner}$, M$_{\rm outer}$) combination. 


\section{Results} \label{sec:results}

\begin{figure}[h!]
\centering
\includegraphics[width=0.35\linewidth]{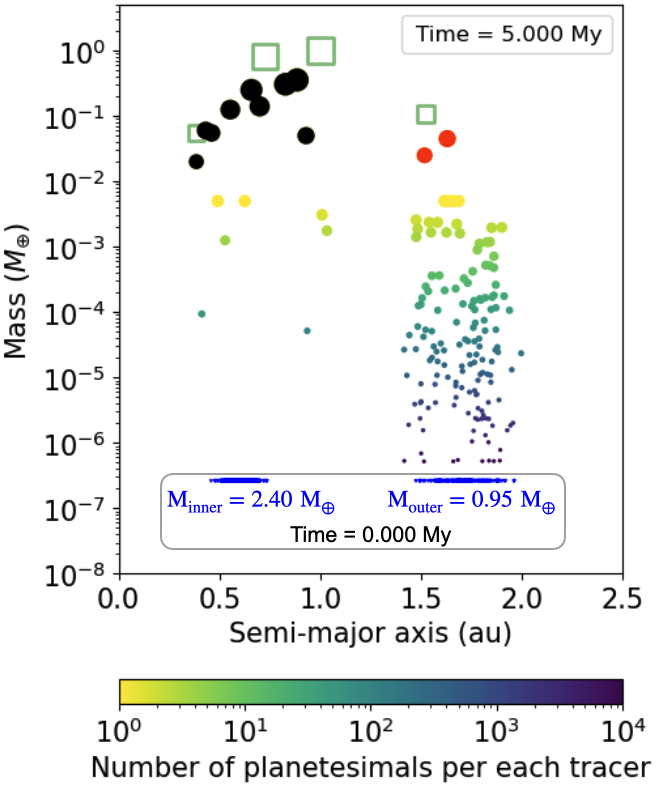}
\caption{Representative case of one of our simulations. The initial distribution of planetesimals (Figure~\ref{fig:fig1}) is in blue with labels showing their initial M$_{\rm inner}$ and M$_{\rm outer}$ masses. At T~=~5~My (end of simulation), proto-planets (M~$>$~0.01~M$_{\rm \oplus}$) are represented by black (inner ring) and red (outer ring) symbols. Leftover planetesimals tracers are represented by multi-colored symbols with masses scaled as m$_{\rm p}=$ M$_{\rm tr}$/n$_{\rm p}$ (section \ref{sec:method}), and n$_{\rm p}$ shown in the color bar. Point sizes are scaled to the mass of each object. Green squares demarcates the real terrestrial planets. $q=$~0 and D~=~100~km assumed for the initial SFDs of inner and outer rings.
\label{fig:fig2}}
\end{figure}

We performed a total of 150 simulations for a combination of 5~M$_{\rm inner}$, 5~M$_{\rm outer}$, 2~$q$, and 3~$\tau_{\rm gas}$ values (section \ref{sec:method}). Figure \ref{fig:fig2} shows the result of one representative terrestrial planet formation simulation performed in this work. The final distribution of planetary embryos (proto-planets) marked as black and red symbols broadly reproduces the mass and orbital distribution of observed terrestrial planets (green squares), with precursors of Mercury, Venus and Earth (black) accreting from the inner ring and those of Mars (red) from the outer ring. 

{\rd \cite{Nesvorny2025} followed the systems until the planets were fully formed, i.e., for additional $\approx$~100$-$200~My after the dispersal of the nebular gas disk and instability of the giant planets \citep[e.g.,][]{Clement2018}. However, their results at 5 My were similar to those shown in Figure \ref{fig:fig2}.}
Therefore, it is reasonable to consider that{\rd , in the end,} our final distribution presented in Figure \ref{fig:fig2} would reproduce the terrestrial planet system as in \cite{Nesvorny2025}.
Although not shown, and despite some differences in the number and total mass in proto-planets resulting from different (M$_{\rm inner}$, M$_{\rm outer}$) combinations, we observed similar trend of mass versus semi-major axis distribution in all 150 simulations performed.

Figure \ref{fig:fig2} also shows that a sizable population of leftover planetesimals (multi-colored symbols), mostly from the outer ring tends to survive the protoplanetary disk phase. The long term survival of such population is fundamental as it is the likely source of craters recorded in the terrestrial worlds of the solar system \citep[e.g.,][]{Brasser2020crater,Nesvorny2023}. 

\begin{figure}[h!]
\centering
\includegraphics[width=0.75\linewidth]{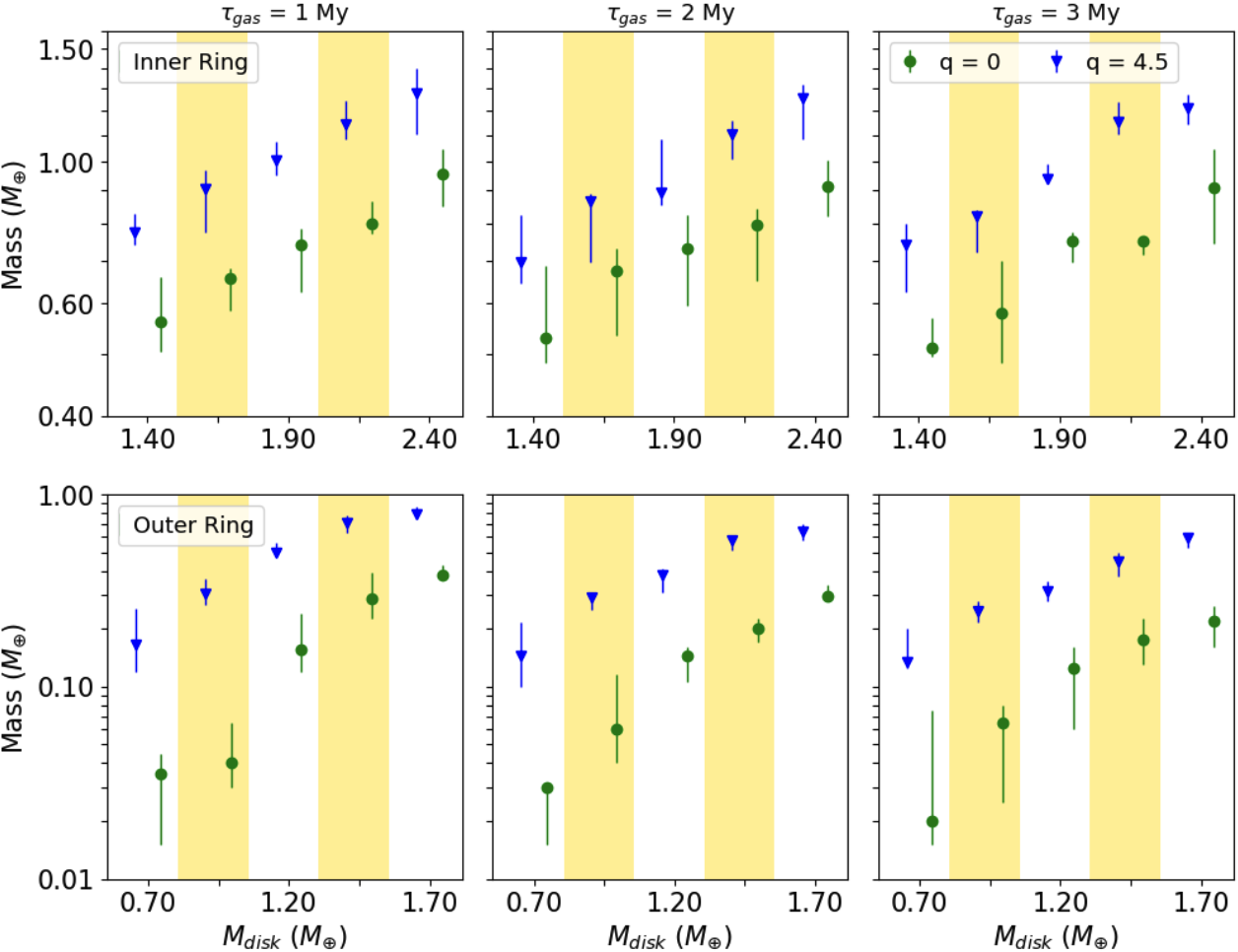}
\caption{Median of the total mass produced in dust for each M$_{\rm inner}$ (top panels) and each M$_{\rm outer}$ (bottom panels). {\rd Note differences in the y-axis limits.} Error bars are limited by the maximum and minimum values of total mass produced in dust over all simulations for each (M$_{\rm inner}$, M$_{\rm outer}$) disk combination.
Different colors are for different initial SFD slopes (see legend). Each panel from left to right represent a different gas disk decay (plot title). Shaded regions in yellow are just to visually separate between cases (different M$_{\rm disk}$, especially for the numerical values not shown in the x-axis). Symbols for the same M$_{\rm disk}$ case are offset in M$_{\rm \oplus}$ to avoid overlap, i.e., each group of green and blue symbols represent one M$_{\rm disk}$ case.
\label{fig:fig3}}
\end{figure}

The initial SFD assumed for the planetesimal population has only minor influence in the final SFD of the leftover evolved populations \citep{Deienno2025}. This is because the large concentration of mass within each ring leads to fast and intense comminution, which in turn leads the SFD to quickly reach collisional equilibrium. However, for what is relevant to this work, the total amount of comminution is substantially different with initially steeper SFD cumulative slopes leading to more dust production (Figure~\ref{fig:fig3}). 

{\rd The difference in the amount of dust production between $q=$~0 and $q=$~4.5 is twofold. In the early stages, the number of small bodies is greater for $q=$~4.5 compared to $q=$~0. These have higher collision rates \citep{Morbidelli2009}. Thus, larger amounts of dust are produced earlier for $q=$~4.5. It is also observed that a smaller number of larger embryos tend to form in the case $q=$~4.5 compared to $q=$~0 due to runaway accretion \citep{wetherill80}. Those larger embryos stir the leftover planetesimal population more substantially, leading to more dust production even after collisional equilibrium was reached. The total amount of leftover planetesimals also differs from case to case, but the slope of their cumulative SFD reaches nearly the same equilibrium value as reported in details by \cite{Deienno2025} (see their Appendix Figure A.1).}

In general, the median total amount of dust produced when the initial $q=$~4.5 (blue) is a factor of a few larger than with $q=$~0 (green) in the inner ring (top) and a factor of many in the outer ring (bottom). {\rd Note that the limits on the y-axis are different for the plots showing the inner and outer rings.} It is also noticeable that the amount of dust produced in the inner ring can reach an order of magnitude larger than in the outer ring for $q=$~0, whereas it is only a factor of a few larger when $q=$~4.5. This is expected because collision rates scales with orbital distance from the star to the inverse of the third power \citep[e.g.,][]{Bottke2023} as well as proportionally to the total disk mass and is also more intense for initial steeper slopes of the SFD, as previously discussed.

\begin{figure}[h!]
\centering
\includegraphics[width=0.55\linewidth]{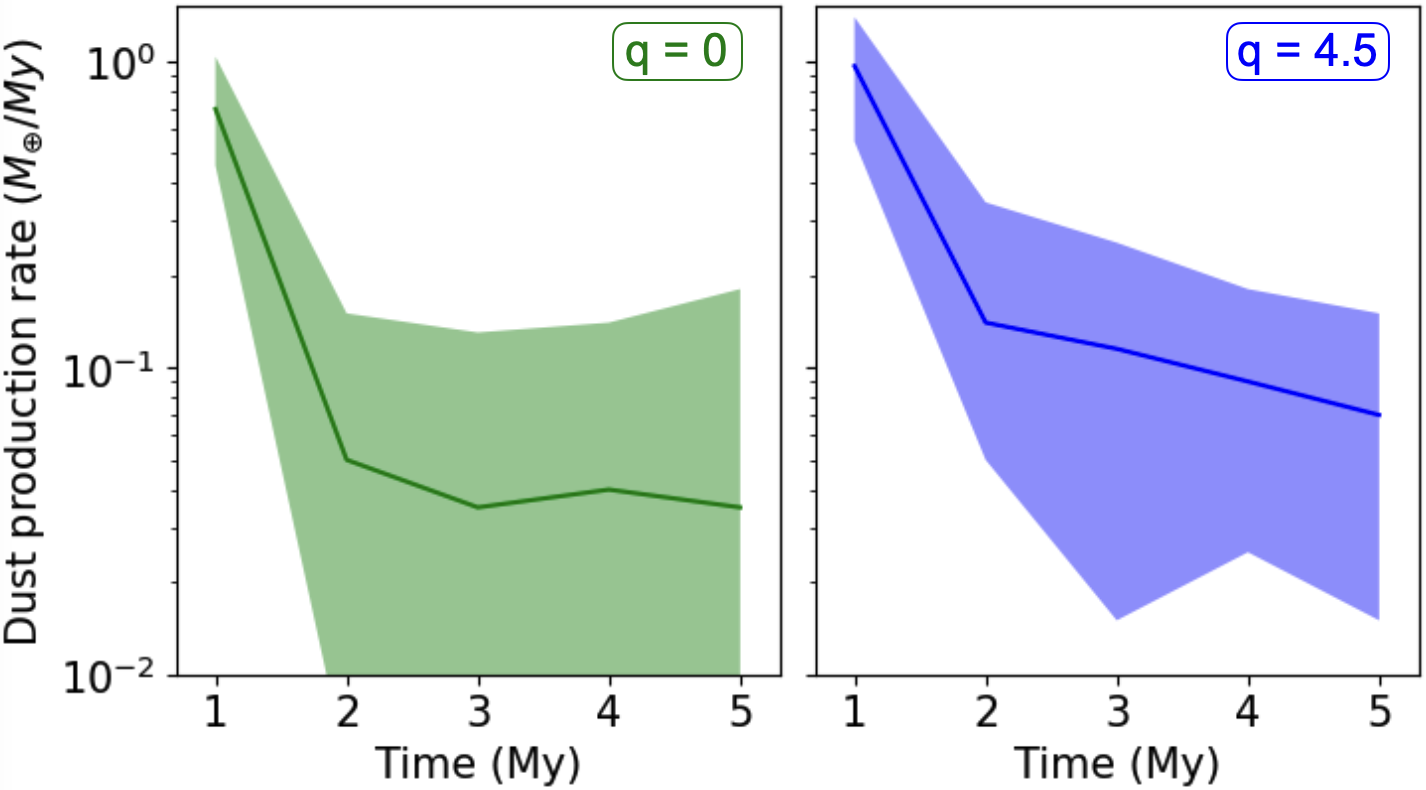}
\caption{Median of the total mass produced in dust over all M$_{\rm disk}=$ M$_{\rm inner}$+M$_{\rm outer}$ runs shown in Figure~\ref{fig:fig3} (top and bottom panels combined) for $q=$~0 (green; left panel) and $q=$~4.5 (blue; right panel) in every 1~My time interval. Shaded regions limit the corresponding maximum and minimum values of dust produced for each time interval.
\label{fig:fig4}}
\end{figure}

It is also noticeable from Figure~\ref{fig:fig3} that the timescale of protoplanetary gas disk dispersal has minimum effect in the total amount of dust produced in our runs. This is a result of intense collisional evolution happening at early times. Figure \ref{fig:fig4} shows that regardless of our choice of initial SFD cumulative slope $q=$~0 (left) or 4.5 (right), after the first 2~My of comminution the cumulative mass in dust produced over a million year timescale reaches a sustained steady state that lasts through the entire protoplanetary disk lifetime. 

{\rd We expect this to be the case even if pebble accretion was included in the simulation. On the one hand, some dust mass is expected to be converted back into pebble sizes. On the other hand, pebbles could re-accrete into growing embryos, making them larger, and potential, for stirring the planetesimal disk more, thus compensating dust production. 
Future work is therefore needed to verify whether the total amounts reported here would remain the same.} 

Following Figure~\ref{fig:fig4}, after 2~My of evolution the growing terrestrial planets in our solar system should have steadily produced dust at a median rate of 0.03$-$0.05~M$_{\oplus}$~My$^{-1}$ for $q=$~0 (with an upper limit production of 0.13$-$0.18~M$_{\oplus}$~My$^{-1}$) and/or 0.07$-$0.14~M$_{\oplus}$~My$^{-1}$ for $q=$~4.5 (with an upper limit production of 0.15$-$0.34~M$_{\oplus}$~My$^{-1}$) throughout the solar nebula disk lifetime. It is also noticeable that the minimum dust production rate for $q=$ 0 may reach zero after 2~My while it remains in the range 0.01$-$0.05~M$_{\oplus}$~My$^{-1}$ for $q=$~4.5. 

{\rd Zero dust production occurs only in a few cases where the initial disk masses are small. After 2 My most of the leftover planetesimals SFDs reached collisional equilibrium. The collision rates then scales solely with the mass of the leftover disk (proportionally) and with distance from the star (to the inverse of the third power). Usually in those cases almost all planetesimals in the inner ring are consumed by the forming embryos while the low massive outer ring becomes inefficient to sustain prolonged dust production.}

Since our evolving SFDs are truncated to D~$>$~1~m (section \ref{sec:method}), we do not have the ability to directly simulate the dynamics of the produced dust. We can only compute the dust production rates, but we cannot estimate the dust residence time or dust size distribution. 
Nevertheless, {\rd it is reasonable to consider that the dynamics of gas and dust could lead to dust loss over time. We then try to estimate what the expected steady-state mass of dust to survive in the system. 

The drift of dust particles coupled to gas is equal to the radial speed of the gas due to viscous dissipation v$_{\rm visc}=$~(3/2)$\alpha$(H/r)$^{\rm 2}$v$_{\rm k}$ \citep{Batygin2022}, where $\alpha$ is the effective turbulent viscosity of the gas disk \citep{Shakura1973}, H/r the disk aspect ratio and v$_{\rm k}$ the keplerian velocity of the dust. Around 1 au from the star v$_{\rm k}=$~2$\pi$ au~y$^{-1}$ and H/r~$\approx$~0.05 on our disk \citep{Nesvorny2025}.

The dust drift rate due to the azimuthal drag exerted by the sub-keplerian motion of the gas can be estimated as v$_{\rm drift}\propto$~$\tau_{\rm s}\eta$v$_{\rm k}$ \citep[e.g.,][]{Lambrechts2014}, where $\eta\approx$~1.8$\times$10$^{\rm -3}$ is a measure of the gas pressure support \citep{Nakagawa1986}.  Particles fragment until their mutual velocity falls below v$_{\rm frag}=$~1~m~s$^{-1}$ \citep{Weidenschilling1977}. The dispersion velocity equals the fragmentation velocity for particles whose Stokes number is $\tau_{\rm s}=$~(1/$\alpha$)(v$_{\rm frag}/{\rm c_s})^2$ \citep{Johansen2017}, where ${\rm c_s}={\rm (H/r)}$v$_{\rm k}\approx$~1500~m~s$^{-1}$ is the gas sound speed. For these particles, we have v$_{\rm drift}=$~(1/$\alpha$)(v$_{\rm frag}/{\rm c_s})^2\eta$v$_{\rm k}$.

Whether v$_{\rm visc}$ or v$_{\rm drift}$ is faster depends on the value of $\alpha$. Dust survival will be maximized when v$_{\rm visc}=$~v$_{\rm drift}$, i.e., when gas accretion and dust drift rates are equal. This is achieved for $\alpha\approx$~5$\times$10$^{\rm -4}$, whose value is consistent with estimates of the turbulent evolution of the solar system protoplanetary disk after 1 My \citep{Morbidelli2022}. 

For this value of $\alpha$, v$_{\rm visc}=$~v$_{\rm drift}\approx$~10$^{-5}$~au~y$^{-1}$. We can therefore optimistically assume that for a dust particle produced around 1 au, it would take roughly 0.1~My to reach the star and become lost. In other words, considering that dust is produced continuously over 1 My, we can optimistically interpret that the steady-state of the dust mass to survive in the system over million year timescales is roughly 1/10th of the dust production rate reported in Figure \ref{fig:fig4}.
}

Interestingly enough, the amount of dust mass estimated in the inner disk of PDS~70 based on ALMA observations lies within 0.04$-$0.31~M$_{\oplus}$ \citep{Fasano2025}.
{\rd This is about 10 times the total dust mass to survive in our solar system terrestrial region based on our previous estimates (Figure \ref{fig:fig4}).}
So, our computed steady rates for dust production imply that our own solar system after 2~My through its final stages of protoplanetary disk lifetime should be observed by ALMA broadly {\rd as a fainter version of} PDS~70, i.e., as a collisionally generated dusty inner disk with two giant planets inside a disk cavity at larger orbital distances from the star. 

{\rd This difference in observed mass is expected as the higher amount of dust in PDS~70 may be due to a larger mass in the colliding planetesimal population. It could also be due to the extreme depletion in the nebular gas of PDS~70 system \citep{Shibaike2024,Wahhaj2024}. In fact, in a gas starved disk \citep{Canup2002} the dust drift rates evaluated above scales as $\rho_{\rm g}$/$\rho{\rm _d}$ \citep{Batygin2020}, i.e. with the solid-to-gas
mid-plane density ratio. Therefore, the dynamical lifetime of dust might be longer in a gas starved disk like that of PDS~70.}

\section{Summary and Conclusions} \label{sec:conclusion}

In this work we quantified the amount of collisional dust that was produced during the growth of the solar system terrestrial planets and we compared the resulting dust mass budget to ALMA observations of the protoplanetary disk PDS~70.
We adopted the state-of-the-art two source reservoirs framework for terrestrial planet formation from \cite{Nesvorny2025}. In this scenario an inner and chemically reduced planetesimal ring ($\lesssim$~0.7~au) mostly leads to the formation of Mercury, Venus, and Earth while an outer more oxidized ring ($\gtrsim$~1.5~au) forms Mars. The protoplanetary gaseous disk is assumed to be depleted by magnetically driven winds, such that proto-planets undergo convergent migration in a gas-rich environment. 

Using the N-body code {\tt LIPAD} \citep{Levison2012}, we followed the collisional and dynamical evolution of planetesimals and embryos for 5~My while tracking collisional fragmentation and production of dust. 5~My is the presumed lifetime of the solar nebula \citep{Weiss2021}, which is comparable to the estimated $\approx$~5.4{\rd $\pm$1.0}~My age of PDS~70 \citep{Muller2018,Haffert2019}. We explored a range of inner and outer ring masses (1.40$-$2.40~M$_\oplus$ and 0.70$-$1.70~M$_\oplus$, respectively), two representative initial planetesimal SFDs ($q=$~0 with all D = 100~km and $q=$~4.5 for 100~km~$<$~D~$<$~1000~km with $q=$~1.5 for D~$<$~100 km) and three gas dispersal timescales ($\tau_{\rm gas}=$~1$–$3~My).

Our main findings are as follows:

\begin{itemize}
    \item The total mass converted into dust due to collisional grinding increases rapidly during the first $\approx$~2~My of planetary accretion and then enters a sustained steady-state that persists for the remainder of the gas-disk lifetime. When averaged over 1~My intervals we find a median dust production rate of 0.03$-$0.05~M$_\oplus$~My$^{-1}$, with upper limits of 0.13$–$0.18~M$_\oplus$~My$^{-1}$ for $q=0$ and 0.07$–$0.14~M$_\oplus$~My$^{-1}$, with upper limits of 0.15$–$0.34~M$_\oplus$~My$^{-1}$ when $q=4.5$. 
    
    \item Steeper initial SFD cumulative slopes produce systematically more dust by factors of a few, as expected from more efficient collisional comminution. In all cases, the dust production rate becomes largely insensitive to the precise gas dispersal timescale ($\tau_{\rm gas}=$~1$–$3~Myr) once the steady state is 
    reached, reflecting the dominance of early intense collisional evolution.

    \item Because collision rates scale strongly with distance from the star to the inverse of the third power and proportionally to the disk masses \citep[e.g.,][]{Bottke2023}, the inner ring reservoir produces more dust than the outer ring, especially in the $q=$~0 case where differences can reach an order of magnitude. For steeper SFD cumulative slopes ($q=$~4.5), this contrast is reduced to factors of a few, since collisional grinding is more effective throughout the disk. 

    \item {\rd We estimate that in our disk dust could be removed either by viscous accretion into the star or by drift at a rate of $\approx$~10$^{-5}$~au~y$^{-1}$. Therefore, considering that dust is produced continuously over 1 My, we can optimistically interpret that the steady-state of the dust mass produced around 1~au to survive in the system over million year timescales is roughly 1/10th of the reported dust production rates.}

    \item ALMA observations of PDS~70 reveal a dusty inner disk interior to a disk cavity with two confirmed giant planets embedded that disconnect the inner disk from an exterior and farther bright outer disk \citep[e.g.,][]{Benisty2021}. The dust mass inferred for PDS~70's inner disk is $\approx $~0.04$–$0.31~M$_\oplus$ \citep{Fasano2025}. The steady-state dust production rates from our simulations imply that, between $\approx$~2~My after CAIs and the end of the solar nebula, the young solar system would have maintained {\rd up to $\approx $~0.01$–$0.03~M$_\oplus$} of collisionally generated dust in its inner disk. In other words, as seen by ALMA, the early solar system at T~$\gtrsim$~2~My after CAIs would have broadly resembled {\rd a fainter version of} PDS~70 current observations: (i) dust signatures of debris in the inner disk being produced by growing terrestrial planets and (ii) gas giant planets inside a disk cavity in farther distances preventing outer disk dust from crossing their orbits.
\end{itemize}

{\rd That said, two caveats should also be added: 

\begin{itemize}
    \item The dusty inner disk in PDS~70 extends much farther than 1 au, as in the solar system \citep{Casassus2022}. This is important to note because, as previously discussed, there is a strong dependence of dust production with the distance from the star. It is also not impossible that PDS~70 would have close-in super-Earths forming within the inner disk \citep{Mesa2019}. The evaluation, or simple estimate, of how massive the initial PSD~70 disk should be to produce the observed amounts of dust at much larger distances than 1~au when close-in super-Earths are forming, is left as a subject for future study. The problem is to find a specific exoplanet system to compare directly against, as well as their many potential formation and migration histories \citep{Ogihara2018,Jankovic2019,Rufu2025}, which broadens too much the possible candidates, making it difficult to test them all. Here we used the solar system because we have well-constrained state-of-the-art models to simulate \citep[e.g.,][]{Nesvorny2025}.

    \item We do not expect PSD~70 to be an exact system like the solar system. Indeed, a third planet candidate (PDS~70~d) at around 13 au \citep{Christiaens2024,Hammond2025} was proposed to exist in the PDS~70 system. It is therefore not necessarily true that we should expect PDS~70 to have solar system-like terrestrial planets forming near 1 au. PDS~70 also has two confirmed giant planets forming at much larger distances than Jupiter and Saturn are from our Sun \citep{Christiaens2019,Benisty2021}.  
    Furthermore, recent observations of dust structures within the PDS~70 cavity suggest the possible presence of an additional giant planet, with a mass of approximately \(3\,M_{\mathrm{Jup}}\), interior to PDS~70~b. However, further observations are needed to determine whether these structures are genuinely associated with another planet or are merely rotating substructures within the inner disk \citep{Balsalobre-Ruza2026}. 
\end{itemize}

Together, these caveats make it difficult to directly compare the fine structures of the solar system with PDS~70, e.g., the extension of the cavity between the inner dusty disk and giant planets in both systems, the number of giant planets, and the expected masses and radial distance for terrestrial planets. Nonetheless, we can arguably say that the dust observed in PDS~70 inner cavity is fragment generated dust produced during terrestrial planet accretion.} Therefore, despite some potential differences observed in dust fine structures, number of giant planets and their distances to the central star, this work provides, for the first time, evidence that PDS~70 is 
{\rd a scaled version of the solar system, i.e., given the right proportions, the closest analog of the early solar system to be observed.} 

\begin{acknowledgments}
{\rd We greatly acknowledge the anonymous reviewer for their many positive and constructive comments that substantially contributed to improve this work.} The work of R.D. was partially supported by the NASA Emerging Worlds program, grant 80NSSC25K0348, and NASA Exoplanet Research program, grant 80NSSC24K0148. D.N. was acknowledges support from the Center for Lunar Origin and Evolution (CLOE), a team in NASA's SSERVI program (cooperative agreement 80NSSC23M0176).

\end{acknowledgments}

\end{document}